%% file: main.tex
\documentclass[conference]{IEEEtran}

\usepackage{cite}
\usepackage{amsmath,amssymb}
\usepackage{graphicx}
\usepackage{booktabs}
\usepackage{xcolor}
\usepackage{url}
\usepackage{placeins}
\usepackage{tikz}
\usetikzlibrary{arrows.meta}

\usepackage[colorlinks=true,linkcolor=blue!50!black,citecolor=blue!50!black,urlcolor=blue!50!black]{hyperref}

\begin{document}

\title{Are LLM Rankers Worth It? Compact Fine-Tuned Rankers on Two Financial Retrieval Tasks}

\author{
\IEEEauthorblockN{
Yuzhen Hu,
Duy Tuong Phuoc Pham,
Kikwang Kim
}

\IEEEauthorblockA{
Department of Electrical and Computer Engineering\\
University of Houston\\
Houston, TX, USA\\
\{yhu34@uh.edu, dpham43@cougarnet.uh.edu, kkim54@cougarnet.uh.edu\}
}
}

\maketitle

\input{sec/0_abstract}

\input{sec/1_intro}
\input{sec/2_related_work}
\input{sec/fiqa_study}
\input{sec/3_method}

\input{sec/4_experiment}
\input{sec/discussion}
\input{sec/5_conclusion}

\FloatBarrier
\bibliographystyle{IEEEtran}
\bibliography{reference_checked,reference_integrated}

\end{document}

%% file: sec/0_abstract.tex
\begin{abstract}
Large language models (LLMs) offer flexible relevance ranking but impose substantial inference costs. Is this cost justified, or can supervised learning offer a more economical alternative? We study two financial retrieval settings. On FiQA, an open-corpus benchmark, fine-tuning a compact MiniLM reranker yields limited gains over its pretrained starting point (at most 0.351 versus 0.347 nDCG@10), consistent with limits on both evidence accessibility and supervision: a quarter of test queries have no labeled relevant passage among their BM25 top-100 candidates, and 98.7\% of those candidates are unlabeled. PRISM~\cite{ng2025prism}, a published LLM pipeline, derives most of its FiQA gain from a stronger retriever (OpenAI text embeddings) rather than GPT-5 reranking. On FinAgentBench, where the search is confined to a single filing and experts label every passage, our three-model MiniLM pipeline placed second among 50 teams (0.723 nDCG@5), above PRISM (0.712), with deterministic rankings and without its \$0.146 per-query API cost. These findings suggest that the value of LLM-based ranking depends on evidence accessibility and supervision quality: when reliable labels are obtainable, learning relevance offline can offer a competitive alternative to costly query-time reasoning. Code for our FinAgentBench pipeline is available at \url{https://github.com/hutuhehe/icaif25-agentic-retrieval-pipeline}.
\end{abstract}

%% file: sec/1_intro.tex
\section{Introduction}
\label{sec:intro}

Financial document retrieval supports compliance, risk analysis, and investment research, where systems must find evidence in long, structured documents such as SEC filings. LLMs can infer relevance from candidate text without task-specific training~\cite{sun2023chatgpt,choi2025finagentbench}, but query-time inference is costly and its outputs can vary across runs, as illustrated by PRISM~\cite{ng2025prism}. Compact bi-encoders and cross-encoders based on MiniLM~\cite{wang2020minilm,reimers2019sentence,nogueira2019passage} can instead learn relevance offline from labeled examples and score passages efficiently and deterministically. Are LLM rankers worth the cost? We hypothesize that the answer depends on two properties of the retrieval task: the extent to which relevant evidence is accessible in the candidate set and the quality of relevance supervision.

\begin{figure}[!t]
\centering
\includegraphics[width=\columnwidth]{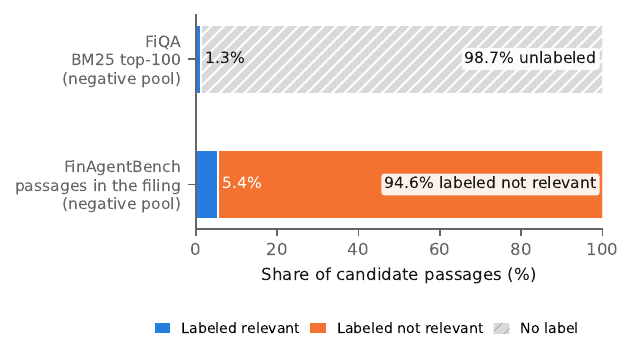}
\caption{Training-negative pools. FiQA: 98.7\% of BM25 top-100 candidates are unlabeled. FinAgentBench: every passage in a filing is expert-graded.}
\label{fig:labels}
\end{figure}

The two benchmarks we study differ substantially in both properties (Table~\ref{tab:settings}). FiQA~\cite{maia2018fiqa,thakur2021beir} retrieves answers from an open corpus of 57,638 passages, making evidence accessibility dependent on first-stage retrieval: for 24.7\% of test queries, the BM25~\cite{robertson2009probabilistic} top 100 contains no labeled relevant passage (Sec.~\ref{sec:fiqa}). FinAgentBench~\cite{choi2025finagentbench}, in contrast, searches within a single filing, where every passage can be scored. The benchmarks also differ in supervision quality (Fig.~\ref{fig:labels}). In FiQA, 98.7\% of the BM25 top-100 candidates are unjudged, so most training negatives sampled from them have never been judged, whereas FinAgentBench provides expert relevance judgments for every passage within the target filing.

\begin{table}[!t]
\caption{The two retrieval settings. Scores are not directly comparable across them.}
\label{tab:settings}
\centering\footnotesize
\setlength{\tabcolsep}{4pt}
\begin{tabular}{@{}lll@{}}
\toprule
 & FiQA & FinAgentBench \\
\midrule
Task & Answer retrieval & Evidence retrieval\textsuperscript{a} \\
Candidates & Open corpus (57,638) & One filing (median 143) \\
Labels & Relevant only (median 2) & Every candidate graded \\
Relevance & Binary & Graded (0--2; 0--4\textsuperscript{a}) \\
Metric & nDCG@10 & nDCG@5 \\
\bottomrule
\multicolumn{3}{@{}l}{\scriptsize \textsuperscript{a}Plus document-type ranking, graded 0--4.}
\end{tabular}
\end{table}

We use these contrasting settings to investigate our hypothesis through two complementary studies. Study I asks whether task-specific fine-tuning improves ranking when both evidence accessibility and supervision quality are limited. On FiQA, we fine-tune a pretrained MiniLM reranker with varying amounts of labeled data, repeat selected full fine-tuning experiments with training labels isolated from held-out judgments, and analyze candidate coverage and label completeness. We also examine PRISM's published ablation~\cite{ng2025prism} to determine whether its FiQA gains come primarily from LLM reranking or better retrieval. Study II examines the contrasting setting: when the search is confined to a single filing and every passage is labeled, can supervised ranking match LLM-based ranking? On FinAgentBench, we compare a compact fine-tuned pipeline (Fig.~\ref{fig:overview}) with LLM-based systems in the same competition~\cite{kagglefinagentbench} in terms of effectiveness and query-time cost.

Within the two settings we study, our results point to three main findings. (i) On open-corpus FiQA, fine-tuning a compact reranker does not reliably beat the pretrained model, consistent with limits in both retrieval and labels. (ii) PRISM's ablation attributes its FiQA gain mainly to a stronger pretrained embedding retriever, which needs no generative sampling; GPT-5 reranking adds nothing beyond a dedicated reranker. (iii) On within-filing FinAgentBench, LLM reasoning does improve on a dedicated reranker, yet with expert labels our fine-tuned MiniLM pipeline placed second of 50 teams, above PRISM, at far lower query-time cost and with deterministic rankings.

%% file: sec/2_related_work.tex
\section{Related Work}
\label{sec:related}

\subsection{Financial QA and Retrieval Benchmarks}

FinQA~\cite{chen2021finqa} and FinanceBench~\cite{islam2023financebench} evaluate financial answer generation; FinAgentBench~\cite{choi2025finagentbench} and FiQA~\cite{maia2018fiqa} evaluate retrieval, the focus of this work. FinAgentBench ranks five document types (SEC filings and earnings call transcripts) and then the passages within the selected document, all graded by experts. FiQA, in its BEIR version~\cite{thakur2021beir}, retrieves from an open corpus of 57,638 answer passages from investment posts on StackExchange, Reddit and StockTwits; a question's relevant passages are its own posted answers, about three per question, so relevant answers elsewhere remain unlabeled. We use these two benchmarks because they differ in search scope and labels. In FiQA's open corpus, first-stage retrieval can limit which passages a reranker sees, and most passages are unjudged; in FinAgentBench, every passage of a single filing can be scored and is graded, so ranking quality matters more.

\subsection{LLM-Based Ranking and Its Cost}

LLMs rank passages in pointwise, pairwise or listwise form~\cite{zhu2023llmir}. Listwise rankers such as RankGPT~\cite{sun2023chatgpt} are limited by input length and sensitive to candidate order; pairwise prompting~\cite{qin2024prp} trades more LLM calls for robustness, and zero-shot LLM rankers have often trailed fine-tuned ones~\cite{qin2024prp}. LiT5~\cite{tamber2025lit5} distills the open listwise reranker RankZephyr~\cite{pradeep2023rankzephyr} into smaller models, and both report FiQA scores on BM25 top-100 candidates. In finance, LLM-based retrieval must also meet cost and latency constraints~\cite{choi2025finder,zhao2024optimizing}. PRISM~\cite{ng2025prism}, a training-free pipeline that placed third in the FinAgentBench competition, ranks document types by in-context learning~\cite{min2022rethinking} and passages by prompting an LLM; on FiQA, it combines an embedding retriever and a Cohere reranker with GPT-5 reranking. Such pipelines are rarely compared with fine-tuned compact rankers on both effectiveness and cost, so whether LLM reasoning justifies its cost often remains unclear.

\subsection{Supervised Retrieval and Ranking}

Retrieval pipelines, including the retrieval stage of retrieval-augmented generation (RAG), typically pair a first-stage retriever, such as BM25~\cite{robertson2009probabilistic}, BM25L~\cite{lv2011lower} or a dense bi-encoder~\cite{karpukhin2020dense,reimers2019sentence}, with a cross-encoder reranker~\cite{nogueira2019passage}, often fusing lexical and dense rankings~\cite{cormack2009reciprocal}. In BEIR, reranking BM25 candidates with a cross-encoder was among the best zero-shot approaches on average~\cite{thakur2021beir}, making such pretrained rerankers a strong starting point; the question is whether in-domain fine-tuning adds to them. Training uses in-batch negatives~\cite{henderson2017efficient} or pairwise margin losses~\cite{hofstatter2020improving}, and hard negatives mined by the model being trained~\cite{xiong2021ance} help but can destabilize training when used alone~\cite{zhan2021optimizing}; Study II uses these techniques. Negatives can also be drawn from the first-stage retriever's top results~\cite{gao2021rethink}, as in Study I, and LoRA~\cite{hu2022lora} adapts transformer weights with low-rank updates instead of the full backbone. Because new methods are often compared against weak baselines~\cite{lin2019neural}, we compare carefully fine-tuned compact rankers with a training-free LLM pipeline, PRISM~\cite{ng2025prism}, on both benchmarks.

\subsection{Incomplete Relevance Labels}

Open-corpus benchmarks usually judge only a few passages per query, and community QA collections that treat posted answers as relevant are known to have incomplete judgments~\cite{hashemi2020antique}; FiQA's labels are built this way. Treating unjudged documents as non-relevant can distort evaluation~\cite{buckley2004incomplete}; on MS MARCO~\cite{nguyen2016ms}, where most queries have a single known relevant passage, the top results of neural rankers are often preferred to the labeled answers~\cite{arabzadeh2022shallow}. Incompleteness also affects training: negatives sampled from retrieved candidates may be unlabeled positives, and RocketQA~\cite{qu2021rocketqa} reports many such false negatives among MS MARCO hard negatives and filters them with a cross-encoder. Prior comparisons of LLM and supervised rankers rarely account for how completely the benchmark is labeled; we ask when complete labels make the supervised alternative competitive.

%% file: sec/fiqa_study.tex
\section{Study I: Open-Corpus Retrieval (FiQA)}
\label{sec:fiqa}
\subsection{Dataset and Experimental Design}
We use the BEIR version of FiQA~\cite{thakur2021beir}, with 57,638 passages and binary relevance labels. The release contains 5,500 training, 500 development and 648 test queries; we hold out 550 training queries (seed 42) for validation, leaving 4,950 for training. BM25 retrieves 100 candidates per query, and all runs rerank the same candidates. We start from the pretrained \texttt{ms-marco-MiniLM-L-6-v2} cross-encoder (about 22M parameters, trained on MS MARCO~\cite{nguyen2016ms}) and compare full fine-tuning with LoRA~\cite{hu2022lora} at ranks 4, 8 and 16, using 50, 200, 500, 2,000 and 4,950 training queries and seeds 42 and 123 (40 adapted runs). Varying the number of training queries tests whether standard fine-tuning on FiQA's labels improves the reranker over its pretrained starting point.

The query counts denote the number of training queries, not query--passage pairs. The cross-encoder jointly encodes a query--passage pair (maximum 512 tokens) and outputs a relevance score. Training uses binary cross-entropy on each positive and up to four BM25 negatives per positive, AdamW, batch size 32, at most 10 epochs, and early stopping on validation nDCG@10 (patience two). Learning rates are $2\times10^{-5}$ for full fine-tuning and $10^{-4}$ for LoRA, which adapts the query and value projections with $\alpha=2r$ and dropout 0.05. We report test nDCG@10, MAP@10, MRR@10, and Recall@100; Recall@100 is fixed by the BM25 candidates and is the same for all rerankers.

\paragraph{Label isolation and clean rerun} The original training code also used validation and test labels when choosing negatives, so held-out labels could have affected training. We therefore reran full fine-tuning with 50, 500 and 2,000 training queries using only training labels, with seed 42 only and otherwise identical training and early stopping. A split check confirmed that no held-out label reached training, and checkpoints were selected on validation and locked before testing.

\subsection{Fine-Tuning Does Not Reliably Help}
\begin{figure}[!t]
\centering
\includegraphics[width=\columnwidth]{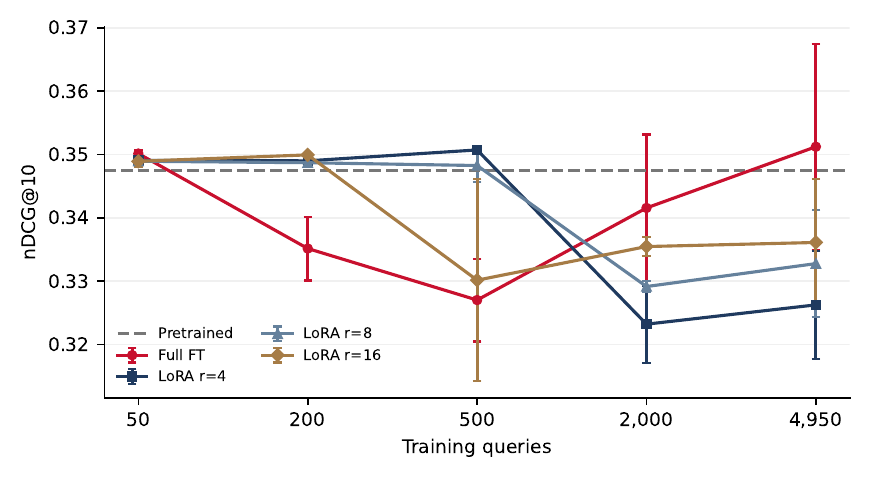}
\caption{FiQA test nDCG@10 by training-query count (original runs; mean and SD over two seeds). Dashed line: pretrained MiniLM. The y-axis spans only 0.32--0.37.}
\label{fig:fiqa-learning}
\end{figure}
\begin{table}[!t]
\caption{FiQA test nDCG@10 of the original runs, mean of seeds 42 and 123. Pretrained: 0.347.}
\label{tab:fiqa-learning}
\centering\footnotesize
\begin{tabular}{@{}rcccc@{}}\toprule
Queries & Full FT & LoRA 4 & LoRA 8 & LoRA 16\\\midrule
50 & 0.350 & 0.349 & 0.349 & 0.349\\
200 & 0.335 & 0.349 & 0.349 & 0.350\\
500 & 0.327 & 0.351 & 0.348 & 0.330\\
2,000 & 0.342 & 0.323 & 0.329 & 0.335\\
4,950 & 0.351 & 0.326 & 0.333 & 0.336\\\bottomrule
\end{tabular}
\end{table}
Fine-tuning does not reliably improve on the pretrained reranker (Table~\ref{tab:fiqa-learning}, Fig.~\ref{fig:fiqa-learning}). BM25 reaches 0.236 nDCG@10 and the pretrained cross-encoder 0.347. The highest-scoring of 20 configurations, full fine-tuning on all 4,950 queries, reaches 0.351 (0.363 and 0.340 for the two seeds), and several fall below 0.347. Query by query, the full-data runs improve 170 of the 648 test queries and hurt 163; the paired-bootstrap 95\% interval of the mean change, $[-0.008, 0.016]$, includes zero.

The dip at 200--500 queries and the recovery at larger sizes also appear in the clean rerun (0.349, 0.317 and 0.347 at 50, 500 and 2,000 queries), so label leakage does not explain them. One plausible reading is that the amount of change outpaces the information in the labels: with 50 queries, the selected checkpoint has taken only about 20 updates and stays near the pretrained model; with 200--500, full fine-tuning updates all 22M weights on few labels, which may pull it away from what the pretrained model learned, and it drops, whereas LoRA, updating far fewer weights, stays near it, except rank 16 at 500 queries (0.330), the LoRA variant with the most trainable parameters, whose two seeds differ widely. With 2,000 or more, full fine-tuning recovers part of the loss, possibly because updating all weights lets it adapt once labels suffice. LoRA, in contrast, does not recover even with more labels: it trains only 37K--147K parameters, about 0.2--0.7\% of an already small 22M model, which may leave too little capacity to make use of the additional labels, and it falls 0.011--0.024 below the pretrained model. These readings are tentative: the methods also differ in learning rate, larger sets train for more updates, and seed variation is large (0.363 versus 0.340 above). Whatever the cause, no configuration reliably beats the pretrained model.

\subsection{Retrieval and Label Limits}
Two factors may limit fine-tuning on FiQA. Retrieval caps every reranker: 24.7\% of test queries have no labeled relevant passage in the BM25 top 100 and score zero regardless of reranking. This alone does not explain the lack of gains, since fine-tuning still does not help on the remaining queries (0.421--0.465 versus 0.461 pretrained). Labels are also incomplete: 98.7\% of BM25 top-100 candidates are unlabeled (Fig.~\ref{fig:labels}), so sampled negatives may include relevant passages, and 90.7\% of a fine-tuned reranker's top 10 are unlabeled, so some gains may go uncredited. We did not test these explanations directly.

\subsection{Retrieval Matters More Than Reranking}
\begin{table}[!t]
\caption{On FiQA, a better retriever adds far more than a better reranker. Top: rerankers on BM25 top-100 candidates (LiT5 and RankZephyr from~\cite{tamber2025lit5}); bottom: PRISM's ablation~\cite{ng2025prism}.}
\label{tab:fiqa-external}
\centering\footnotesize
\setlength{\tabcolsep}{4pt}
\begin{tabular}{@{}lccc@{}}\toprule
System & Params & nDCG@10 & Recall@100\\\midrule
\multicolumn{4}{@{}l}{\emph{Rerankers on fixed BM25 top-100 candidates}}\\
Pretrained MiniLM~\cite{wang2020minilm} & 22M & 0.347 & 0.539\\
Fine-tuned MiniLM, highest (ours) & 22M & 0.351 & 0.539\\
LiT5 base~\cite{tamber2025lit5} & 220M & 0.365 & BM25\\
RankZephyr~\cite{pradeep2023rankzephyr} & 7B & 0.387 & BM25\\
LiT5 XL~\cite{tamber2025lit5} & 3B & 0.417 & BM25\\\midrule
\multicolumn{4}{@{}l}{\emph{PRISM ablation~\cite{ng2025prism}: changing the retriever}}\\
BM25 + cross-encoder & -- & 0.347 & 0.539\\
text-embedding-3-small retriever & -- & 0.550 & 0.778\\
\quad + Cohere rerank-v4.0-fast & -- & 0.626 & 0.812\\
\quad + GPT-5 reranking & -- & 0.624 & 0.831\\\bottomrule
\end{tabular}
\end{table}
On FiQA, better retrieval matters far more than better reranking (Table~\ref{tab:fiqa-external}). With BM25 top-100 candidates fixed, larger rerankers add little: published LiT5 and RankZephyr results~\cite{tamber2025lit5}, which we use because running RankZephyr locally was estimated to take up to 37 hours on our resources, improve on our pretrained MiniLM by 0.018--0.070 nDCG@10. PRISM's ablation~\cite{ng2025prism} instead shows that replacing BM25 with an OpenAI embedding retriever raises Recall@100 from 0.539 to 0.778 and nDCG@10 from 0.347 to 0.550; a Cohere reranker adds 0.076, and GPT-5 reranking adds nothing (0.624). The largest gain thus comes from stronger pretrained retrieval that brings more relevant passages into the candidate set, not from LLM reranking. Candidate pools are not verified to match across studies, so these comparisons are indicative.

%% file: sec/3_method.tex
\section{Study II: Within-Filing Retrieval (FinAgentBench)}
\label{sec:method}

\input{sec/fig_overview}

\subsection{Overview}
\label{sec:method-overview}

FinAgentBench poses two ranking tasks: ranking five document types by their
relevance to a question, and ranking the passages of a
filing~\cite{choi2025finagentbench}. Our system addresses them with three
compact MiniLM-based models~\cite{wang2020minilm} (Fig.~\ref{fig:overview}),
all fine-tuned on the benchmark's expert labels; no LLM is used at inference.
Document-type ranking uses a single bi-encoder (Sec.~\ref{sec:method-doc}).
Passage ranking proceeds in two stages: a retriever, combining a bi-encoder with
BM25L, first selects candidate passages from the filing
(Sec.~\ref{sec:method-retrieval}), and a cross-encoder then reranks these
candidates (Sec.~\ref{sec:method-rerank}). The retriever is trained on relevant passages from anywhere in a filing to improve coverage. The reranker
is trained in two steps: first on focused pairs drawn from the first 80
passages, then refined on the irrelevant passages it still scores highly, so
that it learns to separate real evidence from passages that only look relevant.

\subsection{Document-Type Ranking}
\label{sec:method-doc}

FinAgentBench defines five document types: 10-K annual reports, 10-Q quarterly
reports, 8-K current reports, DEF~14A proxy statements, and earnings reports.
For each question, experts grade every type from 0 to 4. Each type is
represented by its identifier alone, such as 10-K. A bi-encoder initialized from
\texttt{multi-qa-MiniLM-L6-cos-v1}~\cite{reimers2019sentence} embeds the
question and the five identifiers, and ranks the types by cosine similarity.
Adding a one-sentence LLM-written description of each type did not help
(Sec.~\ref{sec:experiments}), suggesting that the pretrained model already captures useful information from
filing identifiers such as 10-K and DEF~14A.

We train the bi-encoder in two phases. The first uses a contrastive loss with
in-batch negatives~\cite{henderson2017efficient}, treating types graded 2 or
higher as positives, or the highest-graded type if none reaches 2. The second
applies the margin-MSE loss~\cite{hofstatter2020improving} to pairs of types
with different grades:
\begin{equation}
  \mathcal{L}_{\text{doc}} =
  \Bigl(\bigl[s(q,t_i)-s(q,t_j)\bigr]-\bigl(g_i-g_j\bigr)\Bigr)^2,
  \quad g_i>g_j,
\end{equation}
where $s(\cdot,\cdot)$ is the cosine similarity and $g_i$ is the expert grade
of type $t_i$, averaged over each batch of pairs. The model thus learns the
full expert ordering rather than a relevant/irrelevant split.

\subsection{Passage Retrieval}
\label{sec:method-retrieval}

The retriever narrows each filing to 140 candidate passages for the reranker.
Because a passage it misses can never be recovered later, it is designed for
recall. It is a bi-encoder initialized from the same checkpoint as the
document-type ranker and trained with in-batch negatives, using up to three
relevant passages per question drawn from anywhere in the filing.

Passages longer than the encoder's window are split into 400-token
sub-passages with a 50-token overlap. Each sub-passage is ranked twice: by the
dense model and by BM25L~\cite{lv2011lower} over a finance-specific tokenizer
that keeps dollar amounts, percentages, tickers, and form identifiers such as
10-K intact. The two rankings are combined by reciprocal rank
fusion~\cite{cormack2009reciprocal}, and each passage takes the highest fused
score among its sub-passages:
\begin{equation}
  S(q,p) = \max_{u\in p}\left(\frac{1}{k+r_{\text{dense}}(u)}
  + \frac{1}{k+r_{\text{BM25L}}(u)}\right),
\end{equation}
where $u$ ranges over the sub-passages of passage $p$, $r(u)$ is the rank of
$u$ under each method, and $k=60$. The top 140 passages by $S(q,p)$ are kept.

\subsection{Passage Reranking}
\label{sec:method-rerank}

Experts grade each passage 0 (irrelevant), 1 (relevant), or 2 (highly
relevant). The reranker is a cross-encoder initialized from
\texttt{ms-marco-MiniLM-L-6-v2}~\cite{nogueira2019passage} and trained with a
pairwise margin loss,
\begin{equation}
  \mathcal{L} = \max\bigl(0,\; 1 - s(q,p^{+}) + s(q,p^{-})\bigr),
\end{equation}
where $s(q,p)$ is the cross-encoder score, $p^{+}$ is a relevant passage
(grade 1 or 2), and $p^{-}$ an irrelevant one (grade 0). Under this loss, the reranker
learns only from the pairs it is shown, and the choice of pairs can matter as
much as the loss itself~\cite{wu2017sampling}. Our strategy therefore determines
which pairs the reranker sees, in two steps.

\paragraph{Step 1: focused initial training}
This step uses only the first 80 passages of each filing. In the training
data, relevant passages are about 1.7 times more frequent in this region than
in the rest of the filing (6.7\% vs.\ 3.9\%), and for 82\% of questions with a
highly relevant (grade 2) passage, at least one lies within it. Pairs drawn
from this region contrast evidence with nearby passages rather than with
distant, obviously irrelevant ones, in the spirit of training rerankers on
localized negatives~\cite{gao2021rethink}. Even within this region, irrelevant
passages far outnumber relevant ones, so we randomly sample at most five times
as many irrelevant passages as relevant ones, pair every relevant passage with
each sampled irrelevant one, and keep at most 50 pairs per question.

\paragraph{Step 2: light refinement on remaining errors}
Step~1 never sees passages beyond the first 80 and draws its negatives at
random. Step~2 therefore continues training the Step~1 model on the
irrelevant passages it still scores highly. At each epoch, the current
reranker re-scores all passages of the training questions, and irrelevant
passages scoring above the 75th percentile of a question's scores become hard
negatives, mined by the model being trained as in ANCE~\cite{xiong2021ance}.
Relevant passages are paired with both hard and easy negatives, and up to 50
pairs per question are sampled. Keeping easy negatives alongside hard ones
follows evidence that hard negatives alone make training
unstable~\cite{zhan2021optimizing}. The step is deliberately light: it runs on
about 1\% of the training questions, so that the reranker corrects its
remaining errors without losing what it learned in Step~1.

At inference, each of the 140 candidates is represented by up to five of its
sub-passages, those ranked highest during retrieval. The reranker scores each
sub-passage, each passage takes its highest score, and the five highest-scoring
passages are returned.

%% file: sec/fig_overview.tex
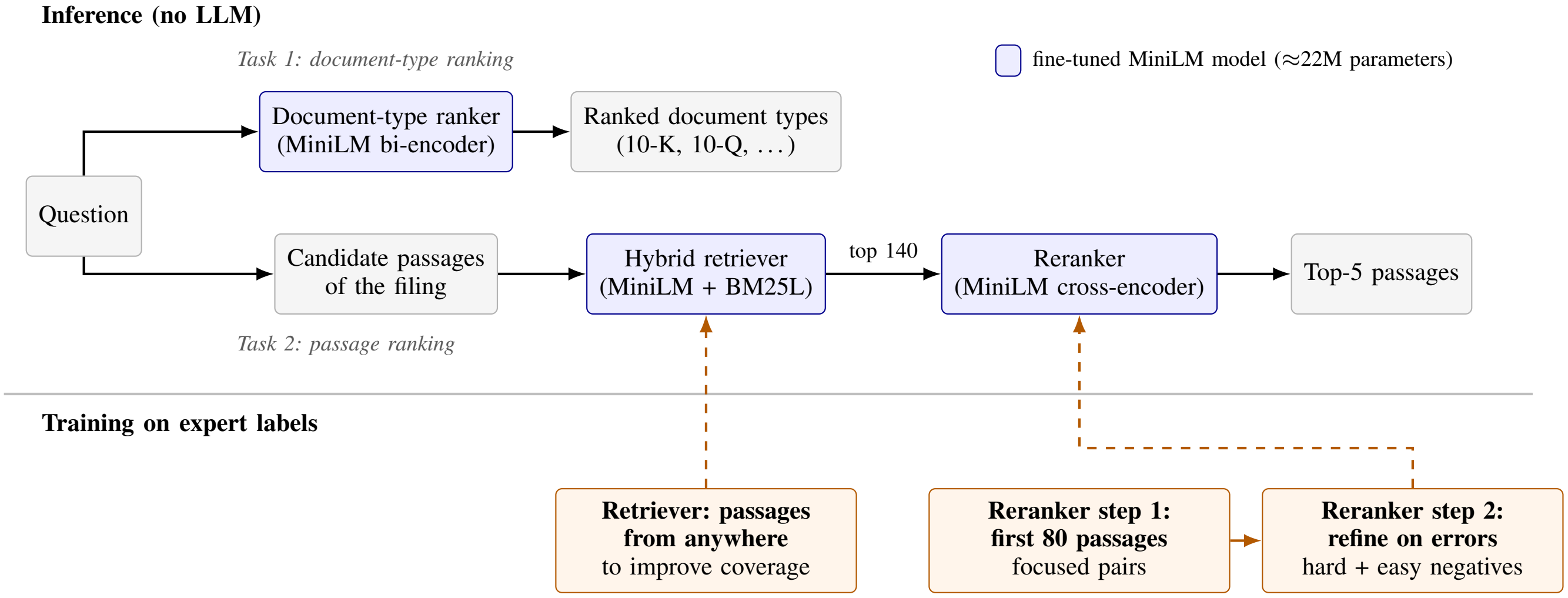
\begin{figure*}[!t]
\centering
\begin{tikzpicture}[
    font=\footnotesize,
    box/.style={draw, rounded corners=2pt, align=center, inner sep=4pt, minimum height=0.9cm},
    model/.style={box, fill=blue!7, draw=blue!55!black},
    io/.style={box, fill=gray!8, draw=gray!60},
    train/.style={box, fill=orange!8, draw=orange!70!black, text width=3.1cm},
    arr/.style={-{Latex[length=2mm]}, thick},
    dsh/.style={-{Latex[length=2mm]}, dashed, thick, orange!70!black},
    lbl/.style={font=\footnotesize\bfseries, anchor=west},
    task/.style={font=\scriptsize\itshape, text=gray!70!black, anchor=west}
]
\node[lbl] at (-0.6,2.25) {Inference (no LLM)};
\node[io] (q) at (0,0) {Question};
\node[task] at (1.6,1.75) {Task 1: document-type ranking};
\node[model] (doc) at (3.4,0.95) {Document-type ranker\\(MiniLM bi-encoder)};
\node[io] (types) at (7.0,0.95) {Ranked document types\\(10-K, 10-Q, \ldots)};
\node[task] at (1.6,-1.45) {Task 2: passage ranking};
\node[io] (pass) at (3.4,-0.65) {Candidate passages\\of the filing};
\node[model] (ret) at (7.0,-0.65) {Hybrid retriever\\(MiniLM + BM25L)};
\node[model] (rr) at (11.2,-0.65) {Reranker\\(MiniLM cross-encoder)};
\node[io] (out) at (14.6,-0.65) {Top-5 passages};
\draw[arr] (q) |- (doc);
\draw[arr] (doc) -- (types);
\draw[arr] (q) |- (pass);
\draw[arr] (pass) -- (ret);
\draw[arr] (ret) -- node[above, font=\scriptsize]{top 140} (rr);
\draw[arr] (rr) -- (out);
\node[model, minimum height=0.35cm, inner sep=2pt] (leg) at (10.4,1.75) {\phantom{x}};
\node[anchor=west, font=\scriptsize] at (leg.east) {fine-tuned MiniLM model ($\approx$22M parameters)};
\draw[gray!50, thick] (-0.9,-2.0) -- (16.3,-2.0);
\node[lbl] at (-0.6,-2.35) {Training on expert labels};
\node[train] (rtrain) at (7.0,-3.65) {\textbf{Retriever: passages from anywhere}\\to improve coverage};
\node[train] (s1) at (11.2,-3.65) {\textbf{Reranker step 1:}\\\textbf{first 80 passages}\\focused pairs};
\node[train] (s2) at (14.95,-3.65) {\textbf{Reranker step 2:}\\\textbf{refine on errors}\\hard + easy negatives};
\draw[arr, orange!70!black] (s1) -- (s2);
\draw[dsh] (rtrain.north) -- (ret.south);
\draw[dsh] (s2.north) -- ++(0,0.45) -| (rr.south);
\end{tikzpicture}
\caption{Overview of our FinAgentBench system. Top: two FinAgentBench tasks share the question; a
document-type ranker orders document types, and a hybrid retriever selects
candidate passages that a cross-encoder reranks. All three models are compact
MiniLM encoders, and no LLM is used at inference. Bottom: the retriever is
trained on relevant passages from anywhere in the filing to maximize recall, while the reranker is first
trained on focused pairs from the first 80 passages and then refined on the
irrelevant passages it still scores high (hard negatives), mixed with easier
ones.}
\label{fig:overview}
\end{figure*}

%% file: sec/4_experiment.tex
\subsection{Experimental Setup}
\label{sec:setup}\label{sec:experiments}

\paragraph{Data and splits}
The Kaggle release of FinAgentBench~\cite{kagglefinagentbench} contains 4,986
document-ranking and 18,855 passage-ranking training examples. We hold out 5\%
of each, sampled with a fixed seed, as a validation split, leaving 4,736/250
(document) and 17,912/943 (passage) training/validation queries.

\paragraph{Evaluation sets}
We use our validation split for all comparisons and ablations, and report final
results on the official Kaggle private leaderboard~\cite{kagglefinagentbench},
a hidden test set drawn from 200 document-ranking and 200 passage-ranking
queries and scored by the organizers.

\paragraph{Metrics}
We report nDCG@5 with graded relevance, MAP@5, and MRR@5 for both tasks, and
Recall@$k$ of the retriever, the fraction of relevant passages among the top-$k$
candidates passed to the reranker. The leaderboard reports a single nDCG@5
computed over a mix of document-ranking and passage-ranking queries.

\paragraph{Training}
All models are initialized from the public MiniLM checkpoints named in
Sec.~\ref{sec:method} and trained with AdamW, a linear warmup schedule, and
seed 42, using learning rates of $2$--$5\times10^{-5}$ and batch sizes of
16--64. Reranker Step~2 runs on about 1\% of the training questions.
Checkpoints are selected on the validation split (the document-type ranker by
MAP@5, the retriever by candidate recall, and the reranker by nDCG@5).
Public-leaderboard scores were visible during the competition but were not used
for training, checkpoint selection, or tuning. All training and inference run
on a single NVIDIA RTX 4080 GPU (16\,GB); training all three models takes
about 1\,h in total.

\subsection{Results on the Official Leaderboard}
\label{sec:exp-main}

Table~\ref{tab:kaggle-private} reports the historical private leaderboard, which
determines the final standings (the top five entries are also documented in Table~22 of~\cite{ng2025prism}); the public leaderboard shown during the
competition covers only about 30\% of the test queries~\cite{dant2025evalclar}.
Our system placed second of 50 teams with an nDCG@5 of 0.72328, 0.002 below the
first-place system, which combined five LLMs and 65 agents with a fine-tuned
embedding model~\cite{ng2025prism}. Among the other teams that have
described their approaches, the training-free LLM pipeline PRISM~\cite{ng2025prism}
placed third (0.71181) and a multi-stage LLM pipeline~\cite{dant2025kaggle}
placed twelfth (0.68571). Compact fine-tuned models thus reach accuracy
comparable to LLM-based pipelines without per-query LLM calls.

\begin{table}[!t]
\caption{Official FinAgentBench private leaderboard (final standings, nDCG@5, 50 teams).
Approaches are listed where publicly described.}
\label{tab:kaggle-private}
\centering
\footnotesize
\setlength{\tabcolsep}{3pt}
\begin{tabular}{@{}cllc@{}}
\toprule
Rank & Team & Approach & nDCG@5 \\
\midrule
1  & memex     & LLMs + fine-tuned embedder & 0.72497 \\
\textbf{2} & \textbf{Ours} & \textbf{3 fine-tuned MiniLM} & \textbf{0.72328} \\
3  & PRISM     & Training-free LLM        & 0.71181 \\
4  & rlawnsxo  & not disclosed            & 0.70601 \\
5  & currio    & not disclosed            & 0.70195 \\
12 & DanT      & Multi-stage LLM pipeline & 0.68571 \\
-- & Sample submission & Organizer baseline & 0.58068 \\
\bottomrule
\end{tabular}
\end{table}

\subsection{Effect of Fine-Tuning and Ablations}
\label{sec:exp-recipe}

\paragraph{Effect of fine-tuning}
The adapted system improves every measured component, and passage ranking most of all
(Table~\ref{tab:ft-effect}): passage nDCG@5 of the full pipeline more than
doubles, from 0.322 to 0.688, and document-type nDCG@5 rises from 0.70 to
0.91. The retriever gains less (recall 0.928 to 0.949 at depth 120;
Table~\ref{tab:recall}) because it only needs to keep relevant passages in
the candidate pool. The pretrained pipeline was evaluated at depth 80 rather than 120, so this passage-ranking comparison does not isolate fine-tuning. Moving from 120 to 140 changes the adapted system's nDCG@5 by 0.004; pretrained recall rises from 0.871 at depth 80 to 0.928 at 120.

\begin{table}[!t]
\caption{Effect of fine-tuning on each component (validation split).
Passage pipeline: candidate depth 120 (80 for the pretrained pipeline).}
\label{tab:ft-effect}
\centering
\footnotesize
\setlength{\tabcolsep}{4pt}
\begin{tabular}{@{}llcc@{}}
\toprule
Component & Metric & Pretrained & Fine-tuned \\
\midrule
Document-type ranker & nDCG@5     & 0.70  & \textbf{0.91} \\
\midrule
Passage pipeline     & nDCG@5     & 0.322 & \textbf{0.688} \\
                     & MAP@5      & 0.196 & \textbf{0.464} \\
                     & MRR@5      & 0.508 & \textbf{0.841} \\
\bottomrule
\end{tabular}
\end{table}

\paragraph{Filing-type representation}
Table~\ref{tab:doctype} compares two ways of representing each document type:
its identifier alone (e.g., ``10-K''), and the identifier followed by an
LLM-written description. Without fine-tuning, the identifier alone already
reaches 0.70 nDCG@5, and adding the LLM-written description lowers it to 0.68.
After fine-tuning, both reach 0.91, with the identifier alone slightly ahead on
MAP@5 (0.95 vs.\ 0.94). Explicit filing identifiers thus carry the relevance
signal on their own, and LLM-written descriptions did not improve the measured nDCG@5.

\begin{table}[!t]
\caption{Document-type ranking on the validation split. ID: filing-type identifier only; ID\,+\,LLM desc.: identifier followed by an LLM-written description.}
\label{tab:doctype}
\centering
\footnotesize
\setlength{\tabcolsep}{3pt}
\begin{tabular}{@{}llccc@{}}
\toprule
Model & Type text & nDCG@5 & MAP@5 & MRR@5 \\
\midrule
Pretrained & ID & 0.70 & 0.84 & 0.88 \\
Pretrained & ID\,+\,LLM desc. & 0.68 & 0.83 & 0.85 \\
Fine-tuned & ID & \textbf{0.91} & \textbf{0.95} & \textbf{0.99} \\
Fine-tuned & ID\,+\,LLM desc. & \textbf{0.91} & 0.94 & \textbf{0.99} \\
\bottomrule
\end{tabular}
\end{table}

\begin{table}[!t]
\caption{First-stage recall of the hybrid retriever (dense + BM25L) on the
validation split.}
\label{tab:recall}
\centering
\footnotesize
\begin{tabular}{@{}ccc@{}}
\toprule
Depth $k$ & Pretrained & Fine-tuned \\
\midrule
80  & 0.871 & \textbf{0.875} \\
120 & 0.928 & \textbf{0.949} \\
140 & --    & \textbf{0.964} \\
\bottomrule
\end{tabular}
\end{table}

\paragraph{Reranker training}
Table~\ref{tab:hardneg} isolates the two steps of the reranker strategy
(Sec.~\ref{sec:method-rerank}), with the fine-tuned retriever fixed and a
candidate depth of 120. Initial training (Step~1) alone reaches an nDCG@5 of
0.655, and refinement on hard negatives (Step~2) raises it to 0.688.
Refinement should also stay light: continuing to refine our final model on all
training questions, rather than about 1\% of them, lowered nDCG@5 by 0.007 in
a separate evaluation run. At the depth of 140 used in our submission, the
final reranker reaches 0.692.

\begin{table}[!t]
\caption{Reranker training on the validation split (fine-tuned retriever,
candidate depth 120).}
\label{tab:hardneg}
\centering
\footnotesize
\setlength{\tabcolsep}{3pt}
\begin{tabular}{@{}lccc@{}}
\toprule
Strategy & nDCG@5 & MAP@5 & MRR@5 \\
\midrule
Initial training only (Step~1)  & 0.655 & 0.442 & 0.823 \\
+ refinement (Step~2), ours     & \textbf{0.688} & \textbf{0.464} & \textbf{0.841} \\
\bottomrule
\end{tabular}
\end{table}

\subsection{Inference Cost and Stability}
\label{sec:exp-cost}

\paragraph{Deployment cost}
Table~\ref{tab:efficiency} compares inference cost per question, counting
both tasks; latencies are comparable only within a setting. PRISM's figures
were measured through Azure-hosted API endpoints~\cite{ng2025prism} and thus
include service and network overhead, reflecting end-to-end deployment cost
rather than a hardware-matched comparison. In that sense, our three MiniLM-L6
models (about 22M parameters each) run locally in about 1\,s per question on a
single RTX 4080 with no per-query fees, whereas PRISM's submitted GPT-5
configuration takes 84.6\,s and \$0.146 per question at slightly lower
official leaderboard score (0.712 vs.\ 0.723), and even its cheapest reported configuration takes 15.4\,s. The latter configurations were evaluated after the competition on re-annotated judgments; their scores are not compared with the original private leaderboard.

\paragraph{Public reproducibility}
The notebook that produced our final submission~\cite{hu2025kagglenotebook}
runs on a free Kaggle T4 GPU and processes all 200 evaluation questions in
693\,s including model loading, i.e., at most 3.5\,s per question.

\paragraph{Determinism and stability}
The rankers score each passage without generative sampling, which supports reproducibility under fixed software, hardware and model settings. Design choices can be checked on the labeled validation split without leaderboard submissions.
Generative pipelines can exhibit run-to-run variation. PRISM reports private-leaderboard scores of 0.70491--0.71818 across nine submissions of the same configuration (Table~37 in~\cite{ng2025prism}). This range (0.01327) exceeds the difference between PRISM's selected submission and ours (0.01147), so these comparisons are descriptive rather than evidence of statistical superiority.

\begin{table}[!t]
\caption{Inference cost per question and private nDCG@5. Compare latency
within groups only.}
\label{tab:efficiency}
\centering
\footnotesize
\setlength{\tabcolsep}{3pt}
\begin{tabular}{@{}lccc@{}}
\toprule
System & nDCG@5 & Time/question & API cost \\
\midrule
\multicolumn{4}{@{}l}{\emph{API-served (Azure), as reported in~\cite{ng2025prism}}}\\
PRISM, GPT-5 (submitted)    & 0.712 & 84.6\,s & \$0.1462 \\
PRISM, grok-4-20-reasoning  & --    & 48.9\,s & \$0.1415 \\
PRISM, DeepSeek-V4-Flash    & --    & 18.5\,s & \$0.0284 \\
PRISM, Llama-4-Maverick     & --    & 17.0\,s & \$0.0133 \\
PRISM, gpt-oss-120b         & --    & 15.4\,s & \$0.0083 \\
\midrule
\multicolumn{4}{@{}l}{\emph{Local, Kaggle T4 (public notebook)}}\\
Ours (3 $\times$ MiniLM-L6) & \textbf{0.723} & $\leq$3.5\,s & \$0 \\
\midrule
\multicolumn{4}{@{}l}{\emph{Local, single RTX 4080}}\\
Ours (3 $\times$ MiniLM-L6) & \textbf{0.723} & $\approx$\textbf{1\,s} & \textbf{\$0} \\
\bottomrule
\end{tabular}
\end{table}

%% file: sec/discussion.tex
\section{Discussion}
\label{sec:discussion}
\paragraph{Implications} Our results suggest an order of investment for financial retrieval. First, measure first-stage recall: when relevant evidence rarely reaches the candidate set, as on FiQA, first-stage retrieval is the main bottleneck, since no reranker can rank a passage it never sees. There, a stronger retriever built on a large pretrained embedding model, which scores passages without generation, helped far more than any reranker. Second, when retrieval is not the bottleneck, as on FinAgentBench, where searching a single filing reaches 0.949 recall at depth 120, ranking quality matters most. If expert labels exist, fine-tuning compact rankers is a cheap and deterministic option worth trying before LLM reranking. Without such labels, LLM reranking is likely the stronger choice: in PRISM, the LLM step improves on a dedicated reranker (0.613 versus 0.546 passage nDCG@5)~\cite{ng2025prism}.

\paragraph{Limitations and future work} Our conclusions rest on two benchmarks, which may not represent all financial retrieval settings. Because the benchmarks differ in many respects besides evidence accessibility and supervision quality, our comparison cannot isolate either factor, and our explanations, such as the role of incomplete labels, remain untested. Our experiments are also limited in scale: few seeds, one fine-tuning recipe, and published rather than matched LLM baselines. Future work could vary evidence accessibility and supervision quality within a single benchmark, for example by removing most FinAgentBench labels, and extend the comparison to more financial retrieval tasks.

%% file: sec/5_conclusion.tex
\section{Conclusion}
\label{sec:conclusion}
Are LLM rankers worth the cost? In our two settings, the answer appeared to depend on evidence accessibility and supervision quality. On open-corpus FiQA, gains came from a stronger retriever, not from fine-tuning or LLM reranking. On within-filing FinAgentBench, a compact ranker trained on expert labels placed above an LLM pipeline at far lower cost. Before paying for LLM reranking, check whether relevant passages make it into the candidate set and whether reliable labels exist.

\section*{Acknowledgment}
The authors used OpenAI Codex and Anthropic Claude to assist with code development and verification for the FiQA experiments and with editing and revising text throughout the paper. All content was reviewed and revised by the authors, who take full responsibility for this work.